\documentclass[aps, prl, 10pt, twocolumn, superscriptaddress, preprintnumbers, floatfix]{revtex4-2}

\usepackage[colorlinks=true,breaklinks=true]{hyperref}
\hypersetup{allcolors=[rgb]{0.0 0.0 0.75},linkcolor=[rgb]{0.75 0.05 0.05}}
\usepackage[dvipsnames]{xcolor}
\usepackage{mathtools}
\usepackage{amsmath}
\usepackage{amsfonts}
\usepackage{amssymb}
\usepackage{bbold}
\usepackage{upgreek}
\usepackage{bm}
\usepackage{soul}
\long\def\exclude#1{}
\usepackage{orcidlink}
\usepackage{slashed}
\usepackage{microtype}

\newcommand{\bk}{{\bf k}}
\newcommand{\br}{{\bf r}}
\newcommand{\bv}{{\bf v}}
\newcommand{\bp}{{\bf p}}
\newcommand{\ps}{{\sf p}}
\newcommand{\sOmega}{{\sf \Omega}}
\newcommand{\GF}{G_{\rm F}}

\begin{document}
\title{Matter Refraction Drives Slow Neutrino Flavor Instabilities in Supernovae}

\author{Damiano F.\ G.\ Fiorillo \orcidlink{0000-0003-4927-9850}}
\email{damiano.fiorillo@gssi.it}
\affiliation{Gran Sasso Science Institute (GSSI), Viale Francesco Crispi 7, 67100 L’Aquila, Italy}

\author{Georg~G.~Raffelt~\orcidlink{0000-0002-0199-9560}}
\affiliation{Max-Planck-Institut f\"ur Physik, Boltzmannstra\ss e~8, 85748 Garching, Germany}

\begin{abstract}
Despite the large matter potential $\lambda=\sqrt{2}\GF n_e$ in a supernova core, the much smaller mass-induced splitting $\omega_E=\Delta m^2/2E$ can trigger ``slow'' instabilities of neutrino flavor coherence because, unlike the leading matter potential, $\omega_E$ depends on neutrino energy $E$ and retains its sign for antineutrinos. These properties are shared by subleading contributions to matter refraction arising from the finite $W$-boson mass and from virtual beta processes on nucleons. We show that near and below the neutrinosphere, these small refractive corrections can significantly exceed $\omega_E$ and become the main driver of slow instabilities, which can thus occur without neutrino masses. These refractive splittings can also exceed collisional broadening, suggesting an important role in collisional flavor instabilities.
\end{abstract}

\maketitle

\textbf{\textit{Introduction}}---In a supernova (SN) core, the neutrino energy shift caused by matter refraction far exceeds the vacuum oscillation frequencies $\omega_E=\Delta m^2/2E$. Propagation eigenstates thus nearly coincide with weak-interaction eigenstates, apparently suppressing flavor conversion \cite{Wolfenstein:1979ni} until neutrinos encounter an MSW resonance at large distances \cite{Mikheyev:1985zog, Dighe:1999bi}. However, neutrino--neutrino refraction \cite{Pantaleone:1992eq, Pantaleone:1994ns} can destabilize a flavor-diagonal state~\cite{Samuel:1993uw}: a small flavor coherence induces an off-diagonal refractive potential that feeds back on and amplifies the coherence (see Refs.~\cite{Tamborra:2020cul, Volpe:2023met, Johns:2025mlm, Fiorillo:2026gzy} for recent reviews).

Among these instabilities are slow modes, defined by their dependence on $\omega_E$ \cite{Hannestad:2006nj, Banerjee:2011fj, Fiorillo:2024pns, Fiorillo:2025ank, Fiorillo:2025kko}, whereas the huge matter potential merely produces a common precession. Attention has mostly focused on fast modes~\cite{Sawyer:2005jk, Sawyer:2015dsa, Chakraborty:2016lct, Izaguirre:2016gsx, Fiorillo:2024bzm, Fiorillo:2024uki}, which develop even for vanishing neutrino masses, although the possible role of $\omega_E$ has also been discussed~\cite{Shalgar:2020xns}. Only recently have slow modes been recognized as potentially triggering the earliest instabilities in SNe~\cite{Fiorillo:2025gkw}, motivating the first numerical studies of their nonlinear relaxation \cite{Padilla-Gay:2025tko, Chen:2026oym, Goimil-Garcia:2026flm} and a closer examination of what drives them.

The leading matter potential comes from the local current--current four-fermion interaction, producing an energy shift $\lambda=\sqrt{2}\GF(n_{e^-}-n_{e^+})$ with opposite sign for neutrinos and antineutrinos. However, the finite mass of the $W$ boson introduces a nonlocal correction~\cite{Notzold:1987ik}
\begin{equation}\label{eq:nonlocal}
\delta_E=
\frac{8\sqrt{2}\GF E}{3m_W^2}
(\varepsilon_{e^-}+\varepsilon_{e^+}),
\end{equation}
where $\varepsilon_{e^\pm}$ are the electron and positron energy densities, assumed ultrarelativistic, and $E$ is the neutrino energy. Like $\omega_E$, the term $\delta_E$ has the same sign for neutrinos and antineutrinos (CP-even) and depends on energy. Historically, this correction was derived before the collective flavor revolution and was deemed negligible in SNe. In the early Universe, instead, nonlocal refraction dominates because of the small matter--antimatter asymmetry.

\begin{figure}
    \vskip-6pt
    \centering
    \includegraphics[width=1.0\columnwidth]{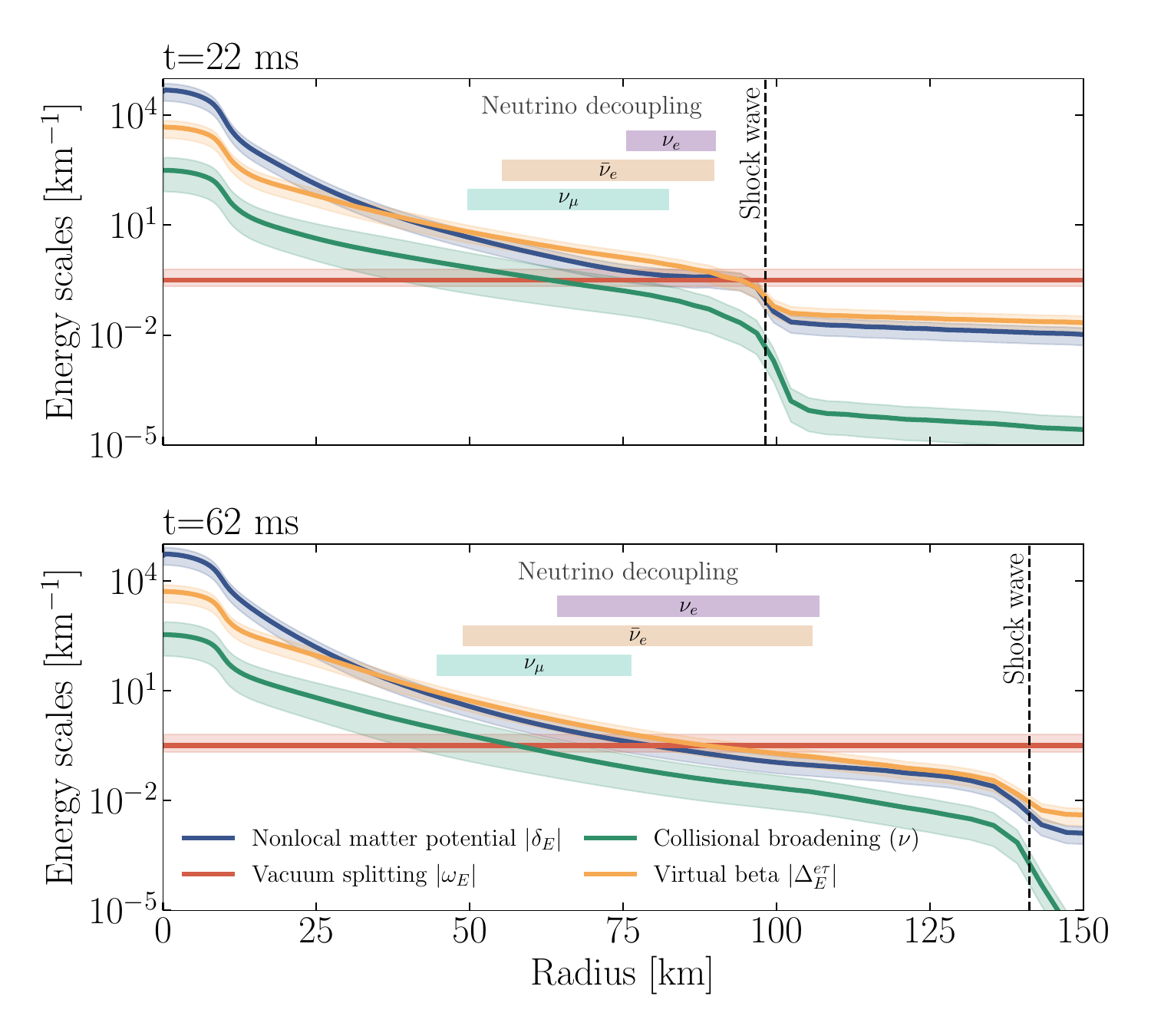}
    \vskip-6pt
    \caption{Refractive scales in a Garching $13.8 M_\odot$ supernova model \cite{Serpico:2011ir, Garching-CC-Archive, Fiorillo:2025gkw}, $22~\mathrm{ms}$ after core bounce (\textit{top}) and $62~\mathrm{ms}$ (\textit{bottom}). We show the nonlocal refractive term $\delta_E$ (blue), the virtual charged-current $\nu_e$--$\nu_\tau$ splitting (orange), the vacuum splitting $\omega_E$ for the atmospheric mass difference \smash{$\Delta m^2=2.5\times 10^{-3}\,\mathrm{eV}^2$} (red), and collisional broadening scale $\Gamma_\bp$ (green). All curves span neutrino energies of \hbox{10--30~MeV}, with central lines at 20~MeV. Horizontal bands indicate the neutrinospheres of each species, estimated from the transport opacity as detailed in the End Matter.}
    \label{fig:splitting}
\end{figure}

The main insight of this Letter is that, in the context of collective flavor instabilities, $\delta_E$ must be compared with $\omega_E$ rather than with $\lambda$. Near the neutrinosphere, precisely where slow instabilities first appear, $\delta_E$ can greatly exceed $\omega_E$ and thus become their main driver. Such instabilities can therefore occur even without neutrino masses. 

The realization that energy-dependent flavor splittings, particularly CP-even ones, can drive flavor instabilities also calls for a reassessment of the traditional hierarchy of neutrino refractive effects. In a companion paper~\cite{Fiorillo:2026ext} we compute the previously neglected energy-dependent flavor splittings induced by virtual charged-current processes.
Remarkably, the CP-even splitting between $\nu_e$ and $\nu_\tau$,
\begin{equation}
    \Delta^{e\tau}_E\simeq\delta_E \frac{4.2\,\mathrm{MeV} n_B}{\varepsilon_{e^-}+\varepsilon_{e^+}},
\end{equation}
can exceed the nonlocal matter potential.

We illustrate these scales in Fig.~\ref{fig:splitting} for two snapshots of a Garching $13.8\,M_\odot$ SN model \cite{Serpico:2011ir, Garching-CC-Archive}, previously used to examine the first appearance of slow flavor instabilities \cite{Fiorillo:2025gkw}. Near the neutrinosphere and at smaller radii, the nonlocal correction $\delta_E$ exceeds both the vacuum frequency $\omega_E$ and the collisional broadening scale $\Gamma_\bp$. The latter comparison suggests that nonlocal refraction may also play an important role in collisional flavor instabilities. The newly determined $\Delta^{e\tau}_E$ from virtual charged-current processes exceeds even $\delta_E$ in the same regions. Thus, several previously neglected refractive scales dominate the slow dynamics below the shock wave.

\textbf{\textit{Equations for flavor evolution}}---In the mean-field approximation, a neutrino gas is described by the density matrices $\rho_\bp(t,\br)$, whose diagonal elements give the occupation numbers, whereas the off-diagonal ones encode flavor coherence. At leading order in spatial gradients, they follow the kinetic equation~\cite{Dolgov:1980cq, Rudzsky:1990vfu, Sigl:1993ctk, Vlasenko:2013fja, Serreau:2014cfa, Fiorillo:2024fnl, Fiorillo:2024wej, Fiorillo:2026byi}
\begin{equation}
    \bigl(\partial_t+\bv\cdot\partial_\br\bigr)\rho_\bp
    =-i\bigl[\sOmega_\bp,\rho_\bp\bigr]+\mathcal C_\bp,
    \label{eq:kinetic}
\end{equation}
where $\bv=\bp/|\bp|$, $\mathcal{C}_\bp$ describes collisions with matter and among neutrinos, and $\sOmega_\bp=\sOmega_{\bp,\rm vac}+\sOmega_{\bp,\rm mat}+\sOmega_{\bp,\nu\nu}$ is the refractive Hamiltonian.

We consider a two-flavor system of $\nu_e$ and $\nu_\mu$. In the weak-interaction basis, the upper-left entry of $\rho_\bp$ is the $\nu_e$ occupation number. Using Pauli matrices, the vacuum Hamiltonian is $\sOmega_{\bp,\rm vac}=-\frac12\omega_E(c_V\sigma_3-s_V\sigma_1)$, with $c_V=\cos2\theta_V$ and $s_V=\sin2\theta_V$ in terms of the vacuum mixing angle. Our reference case is normal mass ordering, with $\Delta m^2=m_2^2-m_1^2>0$ and $0<\theta_V<\pi/4$, meaning that $\nu_e$ is predominantly the lighter mass eigenstate. 

Neglecting muons and bulk motion, the matter term is $\sOmega_{\bp,\mathrm{mat}}=(\lambda-\delta_E)P_e$, where $P_e=\mathrm{diag}(1,0)$. Without flavor mixing and neutrino--neutrino refraction, a $\nu_e$ or $\bar\nu_e$ of mass $m$ and momentum $\bp$ has energy $E_\bp=|\bp|+m^2/2|\bp|\pm(\lambda+\lambda_{\rm NC})-\delta_{|\bp|}$, lower sign for $\bar\nu_e$. The neutral-current potential $\lambda_{\rm NC}$ is flavor universal and therefore drops out of the oscillation Hamiltonian.

Antineutrinos are described by analogous matrices $\overline\rho_\bp$. The neutrino--neutrino refractive Hamiltonian then is
\begin{equation}
    \sOmega_{\bp,\nu\nu}
    =\sqrt{2}\GF\!\int\frac{d^3\bp'}{(2\pi)^3}
    (1-\bv\cdot\bv')\bigl(\rho_{\bp'}-\bar\rho_{\bp'}\bigr).
\end{equation}
We may here neglect the subleading correction from the finite $Z$-boson mass~\cite{Sigl:1993ctk}. Its diagonal contribution is small compared with $\delta_E$ because the neutrino energy density is much smaller than that of electrons. Its off-diagonal contribution, which modifies the collective feedback, is only a small correction to the leading neutrino--neutrino four-fermion interaction.

Antineutrinos can be included in different ways; we follow the convention of Ref.~\cite{Sigl:1993ctk}, where the off-diagonal elements of $\bar\rho_\bp$ are defined in the complex conjugate sense of $\rho_\bp$. With this choice, the equations of motion involve only $\rho_\bp$ and $\bar\rho_\bp$, without explicit complex conjugation. The leading matter potential $\lambda$ then has the same sign for neutrinos and antineutrinos, whereas the vacuum and nonlocal terms have opposite signs. This behavior is reversed relative to the physical energy shifts discussed earlier. It is therefore convenient to treat antineutrino modes formally as neutrino modes with negative energy $E$, so that $\omega_E$ and $\delta_E$ become signed quantities, both odd in $E$, whereas $\lambda$ remains unchanged. We thus parametrize the combined neutrino and antineutrino phase space by $\ps=\{E,\bv\}$ with $-\infty<E<+\infty$ and $\bv=\bp/|\bp|$ a vector on the unit sphere.

Moreover, we adopt the flavor-isospin convention, representing the neutrino flavor content by a spin (polarization) vector: $\nu_e$ is spin up and $\nu_\mu$ is spin down. For antineutrinos, these assignments are reversed, so that $\overline\nu_e$ has the same isospin orientation as $\nu_\mu$. In this convention, $\rho_\ps=\rho_\bp$ for $E>0$ and $\rho_\ps=-\overline\rho_\bp$ for $E<0$. Together with the signed-energy convention, neutrinos and antineutrinos are treated within a unified formalism.

The importance of energy-dependent splittings can now be understood from energy conservation in the emission and absorption of collective flavor waves $\psi$, whose quanta are termed flavomons~\cite{Fiorillo:2025npi, Fiorillo:2026byh}. In this picture, an instability arises when stimulated emission in reactions such as $\bar\nu_e\to\bar\nu_\mu\psi$ exceeds absorption. Subluminal flavomons can be emitted even by massless neutrinos through Cherenkov radiation~\cite{Fiorillo:2024bzm, Fiorillo:2024uki}, resulting in fast instabilities, but it is much easier to stimulate an instability for superluminal flavomons through a small energy shift between $\bar\nu_e$ and $\bar\nu_\mu$, leading to slow instabilities. The energy-independent matter potential $\lambda$ shifts the energy of both the flavor transition and the emitted wave by the same amount and thus cancels from the energy-conservation condition. By contrast, the energy-dependent $\omega_E$ and $\delta_E$ modify the emission and absorption kinematics and can thereby drive flavor instabilities.

Collisions provide another mechanism for flavor instabilities~\cite{Johns:2021qby}, through different broadening of neutrino and antineutrino energy levels~\cite{Fiorillo:2026gzy}. It is now the broadening, rather than an energy shift, that relaxes the kinematic constraints on flavomon emission and absorption. The much larger nonlocal energy splitting may significantly modify these collisional instabilities. For our stability analysis, we account for collisions by assuming that the off-diagonal flavor coherence is damped with a rate $\Gamma_\ps$, generally different for neutrinos and antineutrinos.

\textbf{\textit{Dispersion relation}}---We next linearize the kinetic equation around a flavor-diagonal background. We define the difference of lepton number (DLN) as the difference of the diagonal $\rho_\ps$ elements, meaning $D_{E,\bv}=\rho^{ee}_{E,\bv}-\rho^{\mu\mu}_{E,\bv}$ for $E>0$ and $D_{E,\bv}=-\overline\rho^{\,ee}_{|E|,\bv}+\overline\rho^{\,\mu\mu}_{|E|,\bv}$ for $E<0$. The dispersion relation for a flavomon with four-momentum $K^\mu$ then takes the compact four-dimensional form $\mathrm{det}(\varepsilon_\mu^\nu)=0$ in terms of the flavor dielectric tensor 
\begin{equation}
    \varepsilon^{\mu\nu}
    =g^{\mu\nu}-\sqrt2\GF
    \sum_\ps \frac{D_{\ps}v^\mu v^\nu}
    {k\cdot v-\tilde\omega_E+i\Gamma_{\ps}},
    \label{eq:dispersion}
\end{equation}
where $\sum_\ps=\int_{-\infty}^{+\infty}dE\,E^2/(2\pi)^3\int d^2\bv$ denotes the phase-space integral
and $v^\mu=(1,\bv)$. The shifted flavomon four-momentum is $k^\mu=K^\mu+\lambda^\mu+D^\mu$ with $\lambda^\mu=(\lambda,\boldsymbol{0})$ and $D^\mu=\sqrt{2}\GF\sum_\ps D_{\ps} v^\mu$. Crucially, $\tilde\omega_E=\omega_Ec_V+\delta_E$ includes both the vacuum oscillation frequency $\omega_E$ and the nonlocal refractive shift $\delta_E$. 

When slow instabilities first appear, they emerge close to the light cone, where the shifted four-momentum obeys $\omega=\pm |\bk|+\chi$ and $|\chi|\ll |\bk|$. We denote the upper and lower light cone with $s=\pm 1$. Using $\ell_s^\mu=(1,s\hat{\mathbf{k}})$, the resonance occurs for neutrinos with $\mathbf v=s\hat{\mathbf{k}}$. Following Refs.~\cite{Fiorillo:2025zio, Fiorillo:2025kko, Fiorillo:2026tee}, the dielectric tensor can then be separated into a logarithmic and a regular contribution, $\varepsilon^{\mu\nu}=g^{\mu\nu}-\varepsilon_{\log,s}\ell_s^\mu\ell_s^\nu
-d_s^{\mu\nu}$, where
\begin{equation}
\varepsilon_{\log,s}
=\frac{2\pi s\sqrt2\GF}{|\bk|}\!\!
\int\!\frac{E^2dE}{(2\pi)^3}
D_{E,s\hat{\mathbf{k}}}
\log\biggl[
\frac{2s|\bk|}{\chi-\tilde\omega_E+i\Gamma_{E,s\hat{\mathbf{k}}}}
\biggr]\!,
\end{equation}
and
\begin{equation}
d_s^{\mu\nu}=\sqrt2\GF\sum_\ps
\frac{D_{E,\bv}v^\mu v^\nu
-D_{E,s\hat{\mathbf{k}}}\ell_s^\mu\ell_s^\nu}{|\bk|(s-\hat{\mathbf{k}}\cdot\bv)}.
\end{equation}
The subtraction removes the logarithmic angular singularity from $d_s^{\mu\nu}$, allowing us to neglect $\chi$, $\tilde\omega_E$, and $\Gamma_\ps$ in its denominator. Thus, to leading order, $d_s^{\mu\nu}$ is real and independent of $\chi$. The instability is therefore resonant in angle, dominated by neutrinos nearly along $s\hat{\mathbf{k}}$.

For modes with polarization not orthogonal to $\ell_s^\mu$, the dispersion relation therefore requires $\mathrm{Im}(\varepsilon_{\log,s})=0$. With $\chi=\chi_R+i\chi_I$, this condition becomes
\begin{equation}
\int dEE^2D_{E,s\hat{\mathbf{k}}}
\left[
\arctan\left(\frac{\chi_I+\Gamma_{E,s\hat{\mathbf{k}}}}{\chi_R-\tilde\omega_E}\right)
-\frac{(1-s)\pi}{2}
\right]=0.
\label{eq:slowgrowth}
\end{equation}
The phase is evaluated on the retarded branch, so its values range from $-\pi/2$ to $3\pi/2$.

Equation~\eqref{eq:slowgrowth} depends on $k$ only through $\chi$ and $\hat\bk$. For any propagation direction, we can therefore determine the possible growth rates $\chi_I$ as a function of the displacement $\chi_R$ from the light cone, without solving the full dispersion relation. Its real part subsequently determines the corresponding wavenumbers. Since the vacuum and nonlocal matter contributions enter only through $\tilde\omega_E=\omega_Ec_V+\delta_E$, slow instabilities can be driven by nonlocal refraction even in the limit of vanishing neutrino masses.

\textbf{\textit{Supernova conditions}}---Figure~\ref{fig:splitting} shows that nonlocal refraction $\delta_E$ dominates the flavor-energy splitting nearly up to the shock wave. The overall mechanism of slow instabilities \cite{Fiorillo:2024pns, Fiorillo:2025ank, Fiorillo:2025zio, Fiorillo:2025gkw, Fiorillo:2025kko, Fiorillo:2026tee} does not rely on a specific energy variation of the splitting. Around 20~ms post-bounce, inverse beta processes in accreting matter produce an excess of $\bar\nu_e$ over $\bar\nu_\mu$ near 50~km, enabling slow instabilities. Representative matter conditions are $\rho=5\times10^{11}\,\mathrm{g\,cm^{-3}}$, $Y_e=0.1$, and $T=6\,\mathrm{MeV}$. For thermal equilibrium and charge neutrality, these imply $\mu_e=13\,\mathrm{MeV}$ and $\varepsilon_{e^-}+\varepsilon_{e^+}=5.3\times10^3\,\mathrm{MeV}^4$.

For a representative neutrino energy $E=20$~MeV, the nonlocal potential and vacuum frequency are then $|\delta_E|\simeq3.65\ \mathrm{km}^{-1}$ and $|\omega_E|\simeq0.32\ \mathrm{km}^{-1}$ for the atmospheric mass splitting. The nonlocal correction thus exceeds $|\omega_E|$ by more than an order of magnitude, despite being only about $2\times10^{-7}$ of the leading matter potential. We focus on the $\nu_e$--$\nu_\mu$ sector, neglecting the virtual charged-current refractive splitting among these two flavors; as shown in our companion paper~\cite{Fiorillo:2026ext}, this could amount to 50\% of $\delta_E$. More importantly, in the $\nu_e$--$\nu_\tau$ sector, this splitting $\Delta^{e\tau}_E$ exceeds $\delta_E$, as shown in Fig.~\ref{fig:splitting}, so the slow instabilities driven from refractive splittings grow even more rapidly than our estimate.

\begin{figure}
    \centering
    \includegraphics[width=1.0\columnwidth]{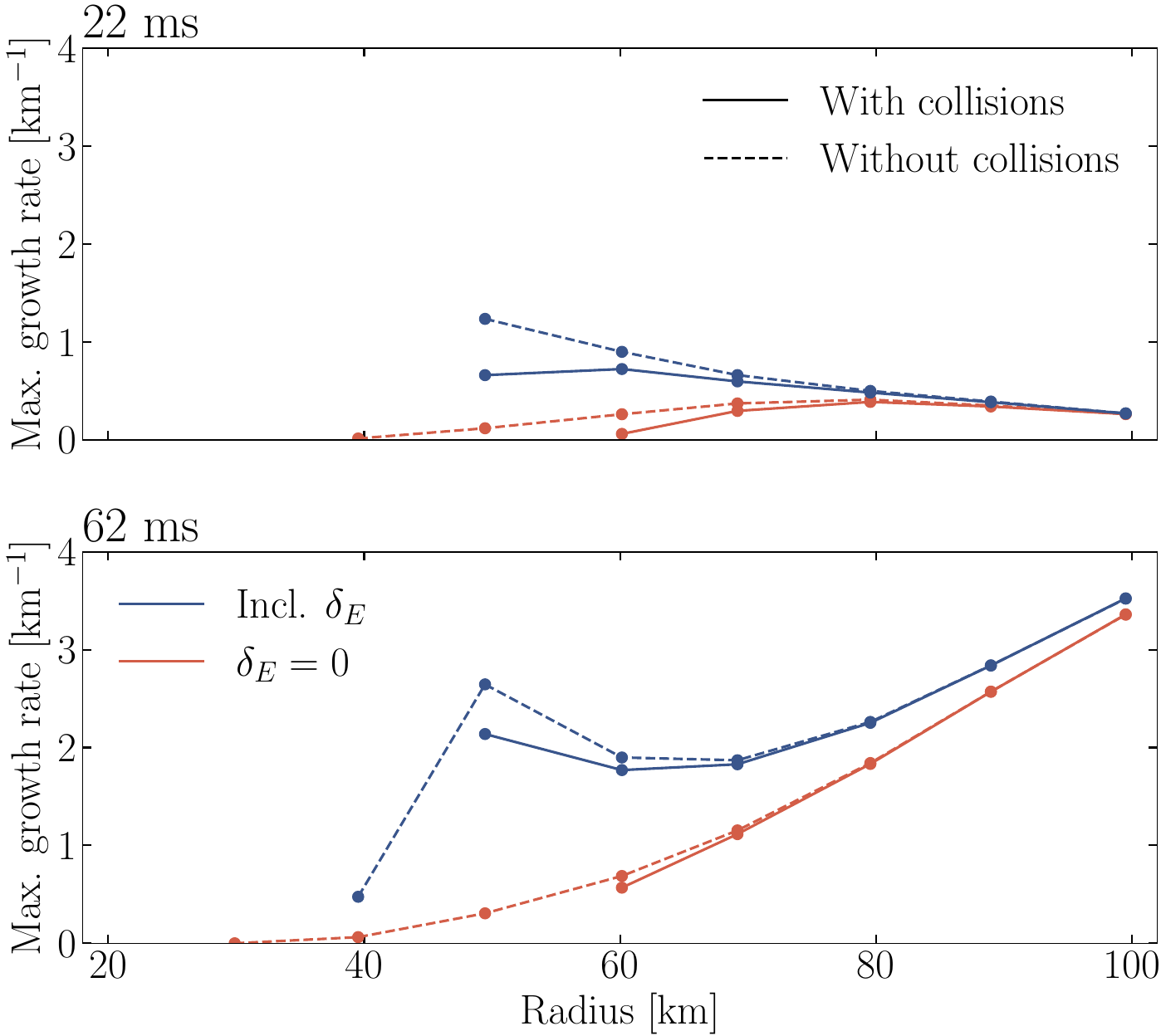}
    \caption{Growth rate of the most unstable mode at each radius, for both snapshots of Fig.~\ref{fig:splitting}, including (blue) and excluding (red) the nonlocal matter refraction. For comparison, we also show the impact of collisions, including (solid) and excluding (dashed) the damping rate $\Gamma_{E,s\hat{\bk}}$ in the solution of Eq.~\eqref{eq:slowgrowth}.}
    \label{fig:growth}
    \vskip-6pt
\end{figure}

To demonstrate the quantitative impact of nonlocal refraction, we solve Eq.~\eqref{eq:slowgrowth} for the SN profiles of Fig.~\ref{fig:splitting}. We first neglect collisions ($\Gamma_{E,\bv}=0$) and compare the growth rates with and without $\delta_E$, shown by the dashed curves in Fig.~\ref{fig:growth}. At each radius, we maximize the growth rate over $\chi_R$ and the propagation direction $\hat\bk$, focusing on the lower light-cone branch ($s=-1$), which produces the strongest instabilities in the region of interest. In the inner regions, nonlocal refraction enhances the growth rate by more than an order of magnitude. Closer to the shock wave, where the vacuum frequency becomes dominant (Fig.~\ref{fig:splitting}), the curves converge as expected.

Thus far we have always assumed normal mass ordering in the atmospheric sector, which is increasingly favored by experiment. In this case, $\omega_E$ and $\delta_E$ have the same sign and reinforce each other. For inverted ordering, $\omega_E$ changes sign, leading to a partial cancellation. However, their different energy dependencies prevent cancellation across the entire spectrum, and slow instabilities remain possible.

Including collisions (solid curves in Fig.~\ref{fig:growth}) reduces the growth rates, particularly in the inner regions. Between 50 and 60~km, however, nonlocal refraction allows an instability to survive that would otherwise be suppressed by collisions. We estimate the damping rate of off-diagonal flavor coherence as $\Gamma_\bp=\Gamma_s+(\Gamma_a+\Gamma_p)/2$, where $\Gamma_a$ and $\Gamma_p$ are charged-current absorption and production rates, and $\Gamma_s$ is the elastic neutrino--nucleon scattering rate (see End Matter). Using standard rates for free nucleons, the representative conditions above give $\Gamma_{\nu_e}\simeq0.77\,\mathrm{km}^{-1}$ and $\Gamma_{\bar\nu_e}\simeq0.35\,\mathrm{km}^{-1}$ at $E=20$~MeV, both smaller than the nonlocal splitting $|\delta_E|\simeq3.65\,\mathrm{km}^{-1}$.

\textbf{\textit{Discussion}}---We have shown that refractive energy splittings that depend on energy, especially if CP-even, can trigger slow instabilities. As such, they should be compared not with the vastly dominant matter potential $\lambda$, but with the vacuum frequency. Our surprising conclusion is that both the nonlocal matter potential, hitherto neglected, and the virtual charged-current refractive splitting, first computed in our companion paper~\cite{Fiorillo:2026ext}, dominate over the vacuum frequency in the inner regions of SNe. For the normal mass ordering considered here, they substantially enhance the growth rates of slow flavor instabilities. More fundamentally, they can drive such instabilities even in the limit of vanishing neutrino masses. At larger radii, the vacuum frequency dominates and these corrections become less important. 

The region near and below the neutrinosphere, where nonlocal refraction becomes dominant, is also precisely where matter gradients can strongly limit the accumulated growth of slow instabilities. We recently showed that these gradients can restrict mass-driven instabilities to about ten e-foldings of growth~\cite{Fiorillo:2026tee}. By enhancing the growth rates in this same region, nonlocal refraction may substantially relax this limitation and allow the instabilities to reach the nonlinear regime. 

Meanwhile, instabilities occurring at larger radii are unaffected by the nonlocal matter potential. Most of the recent literature has not turned to these outer instabilities and forms of flavor evolution, since neutrinos are already modified by the instabilities in the inner region: however, we recently found one such example in the phase-twist instability of electron-capture SNe~\cite{Fiorillo:2026bwb, Mukherjee:2026xyw}.

The enhancement by $\delta_E$ is not universal. At 40~km in the 22-ms snapshot, a weak instability present without $\delta_E$ disappears when it is included. Because $\delta_E$ grows with energy, the harder $\bar\nu_\mu$ population contributes more strongly to flavomon absorption, suppressing rather than enhancing the instability. A weakening is also possible for inverted mass ordering, where the vacuum and nonlocal splittings partially cancel.

The CP-even refractive terms could also significantly modify collisional instabilities. Previous studies considered collisional broadening~\cite{Liu:2023pjw, Liu:2023vtz, Akaho:2023brj, Fiorillo:2023ajs, Zaizen:2025ptx, Wang:2025vbx}, sometimes together with vacuum splittings~\cite{Johns:2021qby, Johns:2022yqy, Xiong:2022zqz, Lin:2022dek, Froustey:2025nbi, Fiorillo:2025zio, Froustey:2026vhm}, at a time when the significance of the much larger refractive splittings near and below the neutrinosphere had not yet been recognized. These splittings can shift the real part of the eigenfrequency, especially for gapless modes, whose frequencies are intrinsically small.

Perhaps more importantly, one should reconsider the relative importance of slow and collisional instabilities. The hierarchy between refractive splittings and collisional broadening shown in Fig.~\ref{fig:splitting} is not specific to our SN model. The virtual charged-current splitting scales as $|\Delta^{e\tau}_E|\propto \GF^2 n_B m_N E$, whereas neutrino--nucleon collision rates scale as $\Gamma_E\propto \GF^2 n_B E^2$. Their ratio is thus parametrically large for $E\ll m_N$, and nonlocal refraction further reinforces this hierarchy.

Both slow and collisional instabilities require DLN crossings~\cite{Dasgupta:2021gfs,Fiorillo:2024bzm}. While spectral crossings do not necessarily imply slow instabilities, the conditions for avoiding them are rather  restrictive~\cite{Fiorillo:2025kko}. Moreover, a small net DLN resonantly enhances both collisional~\cite{Xiong:2022zqz, Liu:2023pjw, Fiorillo:2025zio} and slow instabilities~\cite{Fiorillo:2024pns, Fiorillo:2025zio}. Regions previously identified as supporting only collisional instabilities, notably in neutron star mergers where slow instabilities were sought only in the nonresonant regime~\cite{Froustey:2026vhm}, may therefore support much faster, matter-driven slow instabilities. While collisional instabilities might have been expected to dominate where collisional broadening exceeds the vacuum frequency, even in these regions slow instabilities may well prevail.

{\bf\textit{Acknowledgments}}---We thank Sajad Abbar and Thomas Janka for useful comments on this manuscript. The work of DFGF is funded by the European Union (ERC, NEPTUNE, No.\ 101301124). Views and opinions expressed are those of the authors only and do not necessarily reflect those of the European Union or the European Research Council. Neither the European Union nor the granting authority can be held responsible for them. GGR acknowledges partial support by the German Research Foundation (DFG) through the Collaborative Research Centre ``Neutrinos and Dark Matter in Astro- and Particle Physics (NDM),'' Grant SFB--1258--283604770 and under Germany’s Excellence Strategy through the Cluster of Excellence ORIGINS EXC--2094--390783311.

\bibliographystyle{bibi}
\bibliography{references}

\providecommand{\href}[2]{#2}\begingroup\raggedright\begin{thebibliography}{10}

\bibitem{Wolfenstein:1979ni}
L.~Wolfenstein, \emph{{Neutrino Oscillations and Stellar Collapse}}, \href{https://doi.org/10.1103/PhysRevD.20.2634}{\emph{Phys. Rev. D} {\bfseries 20} (1979) 2634}.

\bibitem{Mikheyev:1985zog}
S.~P. Mikheyev and A.~{\relax{Yu}}. Smirnov, \emph{{Resonance Amplification of Oscillations in Matter and Spectroscopy of Solar Neutrinos}}, {\emph{Sov. J. Nucl. Phys.} {\bfseries 42} (1985) 913}. Translated from {\em Yad. Fiz.} {\bf 42} (1985) 1441.

\bibitem{Dighe:1999bi}
A.~S. Dighe and A.~{\relax{Yu}}. Smirnov, \emph{{Identifying the neutrino mass spectrum from the neutrino burst from a supernova}}, \href{https://doi.org/10.1103/PhysRevD.62.033007}{\emph{Phys. Rev. D} {\bfseries 62} (2000) 033007} [\href{https://arxiv.org/abs/hep-ph/9907423}{{\ttfamily hep-ph/9907423}}].

\bibitem{Pantaleone:1992eq}
J.~T. Pantaleone, \emph{{Neutrino oscillations at high densities}}, \href{https://doi.org/10.1016/0370-2693(92)91887-F}{\emph{Phys. Lett. B} {\bfseries 287} (1992) 128}.

\bibitem{Pantaleone:1994ns}
J.~T. Pantaleone, \emph{{Neutrino flavor evolution near a supernova's core}}, \href{https://doi.org/10.1016/0370-2693(94)01369-N}{\emph{Phys. Lett. B} {\bfseries 342} (1995) 250} [\href{https://arxiv.org/abs/astro-ph/9405008}{{\ttfamily astro-ph/9405008}}].

\bibitem{Samuel:1993uw}
S.~Samuel, \emph{{Neutrino oscillations in dense neutrino gases}}, \href{https://doi.org/10.1103/PhysRevD.48.1462}{\emph{Phys. Rev. D} {\bfseries 48} (1993) 1462}.

\bibitem{Tamborra:2020cul}
I.~Tamborra and S.~Shalgar, \emph{{New Developments in Flavor Evolution of a Dense Neutrino Gas}}, \href{https://doi.org/10.1146/annurev-nucl-102920-050505}{\emph{Annu. Rev. Nucl. Part. Sci.} {\bfseries 71} (2021) 165} [\href{https://arxiv.org/abs/2011.01948}{{\ttfamily 2011.01948}}].

\bibitem{Volpe:2023met}
M.~C. Volpe, \emph{{Neutrinos from dense environments: Flavor mechanisms, theoretical approaches, observations, and new directions}}, \href{https://doi.org/10.1103/RevModPhys.96.025004}{\emph{Rev. Mod. Phys.} {\bfseries 96} (2024) 025004} [\href{https://arxiv.org/abs/2301.11814}{{\ttfamily 2301.11814}}].

\bibitem{Johns:2025mlm}
L.~Johns, S.~Richers and M.-R. Wu, \emph{{Neutrino Oscillations in Core-Collapse Supernovae and Neutron Star Mergers}}, \href{https://doi.org/10.1146/annurev-nucl-121423-100853}{\emph{Annu. Rev. Nucl. Part. Sci.} {\bfseries 75} (2025) 399} [\href{https://arxiv.org/abs/2503.05959}{{\ttfamily 2503.05959}}].

\bibitem{Fiorillo:2026gzy}
D.~F.~G. Fiorillo, \emph{{Collective flavor conversion in dense neutrino plasmas}},  \href{https://arxiv.org/abs/2609.19256}{{\ttfamily 2609.19256}}.

\bibitem{Hannestad:2006nj}
S.~Hannestad, G.~G. Raffelt, G.~Sigl and Y.~Y.~Y. Wong, \emph{{Self-induced conversion in dense neutrino gases: Pendulum in flavour space}}, \href{https://doi.org/10.1103/PhysRevD.74.105010}{\emph{Phys. Rev. D} {\bfseries 74} (2006) 105010} [\href{https://arxiv.org/abs/astro-ph/0608695}{{\ttfamily astro-ph/0608695}}]. Erratum: \href{https://doi.org/10.1103/PhysRevD.76.029901}{{\em Phys. Rev. D} {\bf 76} (2007) 029901}.

\bibitem{Banerjee:2011fj}
A.~Banerjee, A.~Dighe and G.~Raffelt, \emph{{Linearized flavor-stability analysis of dense neutrino streams}}, \href{https://doi.org/10.1103/PhysRevD.84.053013}{\emph{Phys. Rev. D} {\bfseries 84} (2011) 053013} [\href{https://arxiv.org/abs/1107.2308}{{\ttfamily 1107.2308}}].

\bibitem{Fiorillo:2024pns}
D.~F.~G. Fiorillo and G.~G. Raffelt, \emph{{Theory of neutrino slow flavor evolution. Part I. Homogeneous medium}}, \href{https://doi.org/10.1007/JHEP04(2025)146}{\emph{JHEP} {\bfseries 04} (2025) 146} [\href{https://arxiv.org/abs/2412.02747}{{\ttfamily 2412.02747}}].

\bibitem{Fiorillo:2025ank}
D.~F.~G. Fiorillo and G.~G. Raffelt, \emph{{Theory of neutrino slow flavor evolution. Part II. Space-time evolution of linear instabilities}}, \href{https://doi.org/10.1007/JHEP06(2025)146}{\emph{JHEP} {\bfseries 06} (2025) 146} [\href{https://arxiv.org/abs/2501.16423}{{\ttfamily 2501.16423}}].

\bibitem{Fiorillo:2025kko}
D.~F.~G. Fiorillo and G.~G. Raffelt, \emph{{Lepton-Number Crossings are Insufficient for Flavor Instabilities}}, \href{https://doi.org/10.1103/d629-bh5y}{\emph{Phys. Rev. Lett.} {\bfseries 136} (2026) 051001} [\href{https://arxiv.org/abs/2507.22987}{{\ttfamily 2507.22987}}].

\bibitem{Sawyer:2005jk}
R.~F. Sawyer, \emph{{Speed-up of neutrino transformations in a supernova environment}}, \href{https://doi.org/10.1103/PhysRevD.72.045003}{\emph{Phys. Rev. D} {\bfseries 72} (2005) 045003} [\href{https://arxiv.org/abs/hep-ph/0503013}{{\ttfamily hep-ph/0503013}}].

\bibitem{Sawyer:2015dsa}
R.~F. Sawyer, \emph{{Neutrino cloud instabilities just above the neutrino sphere of a supernova}}, \href{https://doi.org/10.1103/PhysRevLett.116.081101}{\emph{Phys. Rev. Lett.} {\bfseries 116} (2016) 081101} [\href{https://arxiv.org/abs/1509.03323}{{\ttfamily 1509.03323}}].

\bibitem{Chakraborty:2016lct}
S.~Chakraborty, R.~S. Hansen, I.~Izaguirre and G.~Raffelt, \emph{{Self-induced neutrino flavor conversion without flavor mixing}}, \href{https://doi.org/10.1088/1475-7516/2016/03/042}{\emph{JCAP} {\bfseries 03} (2016) 042} [\href{https://arxiv.org/abs/1602.00698}{{\ttfamily 1602.00698}}].

\bibitem{Izaguirre:2016gsx}
I.~Izaguirre, G.~Raffelt and I.~Tamborra, \emph{{Fast Pairwise Conversion of Supernova Neutrinos: A Dispersion-Relation Approach}}, \href{https://doi.org/10.1103/PhysRevLett.118.021101}{\emph{Phys. Rev. Lett.} {\bfseries 118} (2017) 021101} [\href{https://arxiv.org/abs/1610.01612}{{\ttfamily 1610.01612}}].

\bibitem{Fiorillo:2024bzm}
D.~F.~G. Fiorillo and G.~G. Raffelt, \emph{{Theory of neutrino fast flavor evolution. Part I. Linear response theory and stability conditions}}, \href{https://doi.org/10.1007/JHEP08(2024)225}{\emph{JHEP} {\bfseries 08} (2024) 225} [\href{https://arxiv.org/abs/2406.06708}{{\ttfamily 2406.06708}}].

\bibitem{Fiorillo:2024uki}
D.~F.~G. Fiorillo and G.~G. Raffelt, \emph{{Theory of neutrino fast flavor evolution. Part II. Solutions at the edge of instability}}, \href{https://doi.org/10.1007/JHEP12(2024)205}{\emph{JHEP} {\bfseries 12} (2024) 205} [\href{https://arxiv.org/abs/2409.17232}{{\ttfamily 2409.17232}}].

\bibitem{Shalgar:2020xns}
S.~Shalgar and I.~Tamborra, \emph{{Dispelling a myth on dense neutrino media: fast pairwise conversions depend on energy}}, \href{https://doi.org/10.1088/1475-7516/2021/01/014}{\emph{JCAP} {\bfseries 01} (2021) 014} [\href{https://arxiv.org/abs/2007.07926}{{\ttfamily 2007.07926}}].

\bibitem{Fiorillo:2025gkw}
D.~F.~G. Fiorillo, H.-T. Janka and G.~G. Raffelt, \emph{{Neutrino-Mass-Driven Instabilities as the Earliest Flavor Conversion in Supernovae}}, \href{https://doi.org/10.1103/jbmx-rbzt}{\emph{Phys. Rev. Lett.} {\bfseries 135} (2025) 231003} [\href{https://arxiv.org/abs/2507.22985}{{\ttfamily 2507.22985}}].

\bibitem{Padilla-Gay:2025tko}
I.~Padilla-Gay, H.-H. Chen, S.~Abbar, M.-R. Wu and Z.~Xiong, \emph{{Flavor equilibration of supernova neutrinos: Exploring the dynamics of slow modes}}, \href{https://doi.org/10.1103/jg14-8p4l}{\emph{Phys. Rev. D} {\bfseries 112} (2025) 043039} [\href{https://arxiv.org/abs/2505.11588}{{\ttfamily 2505.11588}}].

\bibitem{Chen:2026oym}
H.-H. Chen, I.~Padilla-Gay, M.-R. Wu, S.~Abbar and Z.~Xiong, \emph{{Energy-dependent slow collective flavor conversion of supernova neutrinos}},  \href{https://arxiv.org/abs/2608.26847}{{\ttfamily 2608.26847}}.

\bibitem{Goimil-Garcia:2026flm}
M.~Goimil-Garc{\'\i}a and I.~Tamborra, \emph{{Quasisteady flavor configuration of multienergy neutrino ensembles}}, \href{https://doi.org/10.1103/3w9f-wyvl}{\emph{Phys. Rev. D} {\bfseries 114} (2026) 103009} [\href{https://arxiv.org/abs/2608.06464}{{\ttfamily 2608.06464}}].

\bibitem{Notzold:1987ik}
D.~N{\"o}tzold and G.~Raffelt, \emph{{Neutrino dispersion at finite temperature and density}}, \href{https://doi.org/10.1016/0550-3213(88)90113-7}{\emph{Nucl. Phys. B} {\bfseries 307} (1988) 924}.

\bibitem{Serpico:2011ir}
P.~D. Serpico, S.~Chakraborty, T.~Fischer, L.~H{\"u}depohl, H.-T. Janka and A.~Mirizzi, \emph{{Probing the neutrino mass hierarchy with the rise time of a supernova burst}}, \href{https://doi.org/10.1103/PhysRevD.85.085031}{\emph{Phys. Rev. D} {\bfseries 85} (2012) 085031} [\href{https://arxiv.org/abs/1111.4483}{{\ttfamily 1111.4483}}].

\bibitem{Garching-CC-Archive}
Garching core-collapse supernova research archive, \href{https://wwwmpa.mpa-garching.mpg.de/ccsnarchive/}{https://wwwmpa.mpa-garching.mpg.de/ccsnarchive/}.

\bibitem{Fiorillo:2026ext}
D.~F.~G. Fiorillo and G.~G. Raffelt, \emph{{Neutrino Flavor Refraction From Virtual Beta Processes}},  \href{https://arxiv.org/abs/2612.17529}{{\ttfamily 2612.17529}}.

\bibitem{Dolgov:1980cq}
A.~D. Dolgov, \emph{{Neutrinos in the early universe}}, {\emph{Sov. J. Nucl. Phys.} {\bfseries 33} (1981) 700}. [{\em Yad.\ Fiz.} {\bf 33} (1981) 1309].

\bibitem{Rudzsky:1990vfu}
M.~A. Rudzsky, \emph{{Kinetic equations for neutrino spin- and type-oscillations in a medium}}, \href{https://doi.org/10.1007/bf00653658}{\emph{Astrophys. Space Sci.} {\bfseries 165} (1990) 65}.

\bibitem{Sigl:1993ctk}
G.~Sigl and G.~Raffelt, \emph{{General kinetic description of relativistic mixed neutrinos}}, \href{https://doi.org/10.1016/0550-3213(93)90175-O}{\emph{Nucl. Phys. B} {\bfseries 406} (1993) 423}.

\bibitem{Vlasenko:2013fja}
A.~Vlasenko, G.~M. Fuller and V.~Cirigliano, \emph{{Neutrino Quantum Kinetics}}, \href{https://doi.org/10.1103/PhysRevD.89.105004}{\emph{Phys. Rev. D} {\bfseries 89} (2014) 105004} [\href{https://arxiv.org/abs/1309.2628}{{\ttfamily 1309.2628}}].

\bibitem{Serreau:2014cfa}
J.~Serreau and C.~Volpe, \emph{{Neutrino-antineutrino correlations in dense anisotropic media}}, \href{https://doi.org/10.1103/PhysRevD.90.125040}{\emph{Phys. Rev. D} {\bfseries 90} (2014) 125040} [\href{https://arxiv.org/abs/1409.3591}{{\ttfamily 1409.3591}}].

\bibitem{Fiorillo:2024fnl}
D.~F.~G. Fiorillo, G.~G. Raffelt and G.~Sigl, \emph{{Inhomogeneous Kinetic Equation for Mixed Neutrinos: Tracing the Missing Energy}}, \href{https://doi.org/10.1103/PhysRevLett.133.021002}{\emph{Phys. Rev. Lett.} {\bfseries 133} (2024) 021002} [\href{https://arxiv.org/abs/2401.05278}{{\ttfamily 2401.05278}}].

\bibitem{Fiorillo:2024wej}
D.~F.~G. Fiorillo, G.~G. Raffelt and G.~Sigl, \emph{{Collective neutrino-antineutrino oscillations in dense neutrino environments?}}, \href{https://doi.org/10.1103/PhysRevD.109.043031}{\emph{Phys. Rev. D} {\bfseries 109} (2024) 043031} [\href{https://arxiv.org/abs/2401.02478}{{\ttfamily 2401.02478}}].

\bibitem{Fiorillo:2026byi}
D.~F.~G. Fiorillo, G.~G. Raffelt and G.~Sigl, \emph{{Neutrino-antineutrino superfluidity}}, \href{https://doi.org/10.1007/JHEP11(2026)234}{\emph{JHEP} {\bfseries 11} (2026) 234} [\href{https://arxiv.org/abs/2605.27506}{{\ttfamily 2605.27506}}].

\bibitem{Fiorillo:2025npi}
D.~F.~G. Fiorillo and G.~G. Raffelt, \emph{{Collective Flavor Conversions Are Interactions of Neutrinos with Quantized Flavor Waves}}, \href{https://doi.org/10.1103/PhysRevLett.134.211003}{\emph{Phys. Rev. Lett.} {\bfseries 134} (2025) 211003} [\href{https://arxiv.org/abs/2502.06935}{{\ttfamily 2502.06935}}].

\bibitem{Fiorillo:2026byh}
D.~F.~G. Fiorillo and G.~G. Raffelt, \emph{{Quasilinear Theory of Fast Flavor Instabilities}}, \href{https://doi.org/10.1103/f1dk-yk6g}{\emph{Phys. Rev. Lett.} {\bfseries 137} (2026) 171001} [\href{https://arxiv.org/abs/2603.28854}{{\ttfamily 2603.28854}}].

\bibitem{Johns:2021qby}
L.~Johns, \emph{{Collisional Flavor Instabilities of Supernova Neutrinos}}, \href{https://doi.org/10.1103/PhysRevLett.130.191001}{\emph{Phys. Rev. Lett.} {\bfseries 130} (2023) 191001} [\href{https://arxiv.org/abs/2104.11369}{{\ttfamily 2104.11369}}].

\bibitem{Fiorillo:2025zio}
D.~F.~G. Fiorillo and G.~G. Raffelt, \emph{{Dispersion relation of the neutrino plasma: unifying fast, slow, and collisional instabilities}}, \href{https://doi.org/10.1007/JHEP01(2026)147}{\emph{JHEP} {\bfseries 01} (2026) 147} [\href{https://arxiv.org/abs/2505.20389}{{\ttfamily 2505.20389}}].

\bibitem{Fiorillo:2026tee}
D.~F.~G. Fiorillo and G.~G. Raffelt, \emph{{Flavomons in Matter Gradients: Ray Tracing and Amplitude Evolution}},  \href{https://arxiv.org/abs/2604.18689}{{\ttfamily 2604.18689}}.

\bibitem{Fiorillo:2026bwb}
D.~F.~G. Fiorillo, D.~Mukherjee, B.~Dasgupta and G.~G. Raffelt, \emph{{Phase-Twist Instability in a Coprecessing Neutrino Plasma}},  \href{https://arxiv.org/abs/2610.36101}{{\ttfamily 2610.36101}}.

\bibitem{Mukherjee:2026xyw}
D.~Mukherjee, D.~F.~G. Fiorillo, G.~G. Raffelt and B.~Dasgupta, \emph{{Spectral splits in electron-capture supernovae are unstable}},  \href{https://arxiv.org/abs/2612.00164}{{\ttfamily 2612.00164}}.

\bibitem{Liu:2023pjw}
J.~Liu, M.~Zaizen and S.~Yamada, \emph{{Systematic study of the resonancelike structure in the collisional flavor instability of neutrinos}}, \href{https://doi.org/10.1103/PhysRevD.107.123011}{\emph{Phys. Rev. D} {\bfseries 107} (2023) 123011} [\href{https://arxiv.org/abs/2302.06263}{{\ttfamily 2302.06263}}].

\bibitem{Liu:2023vtz}
J.~Liu, H.~Nagakura, R.~Akaho, A.~Ito, M.~Zaizen and S.~Yamada, \emph{{Universality of the neutrino collisional flavor instability in core-collapse supernovae}}, \href{https://doi.org/10.1103/PhysRevD.108.123024}{\emph{Phys. Rev. D} {\bfseries 108} (2023) 123024} [\href{https://arxiv.org/abs/2310.05050}{{\ttfamily 2310.05050}}].

\bibitem{Akaho:2023brj}
R.~Akaho, J.~Liu, H.~Nagakura, M.~Zaizen and S.~Yamada, \emph{{Collisional and fast neutrino flavor instabilities in two-dimensional core-collapse supernova simulation with Boltzmann neutrino transport}}, \href{https://doi.org/10.1103/PhysRevD.109.023012}{\emph{Phys. Rev. D} {\bfseries 109} (2024) 023012} [\href{https://arxiv.org/abs/2311.11272}{{\ttfamily 2311.11272}}].

\bibitem{Fiorillo:2023ajs}
D.~F.~G. Fiorillo, I.~Padilla-Gay and G.~G. Raffelt, \emph{{Collisions and collective flavor conversion: Integrating out the fast dynamics}}, \href{https://doi.org/10.1103/PhysRevD.109.063021}{\emph{Phys. Rev. D} {\bfseries 109} (2024) 063021} [\href{https://arxiv.org/abs/2312.07612}{{\ttfamily 2312.07612}}].

\bibitem{Zaizen:2025ptx}
M.~Zaizen, \emph{{Spectral diversity in collisional neutrino-flavor conversion: Flavor equipartition or swap}}, \href{https://doi.org/10.1103/PhysRevD.111.103029}{\emph{Phys. Rev. D} {\bfseries 111} (2025) 103029} [\href{https://arxiv.org/abs/2502.09260}{{\ttfamily 2502.09260}}].

\bibitem{Wang:2025vbx}
T.~Wang, H.~Nagakura, L.~Johns and A.~Burrows, \emph{{Effect of the collisional flavor instability on core-collapse supernova models}}, \href{https://doi.org/10.1103/z3qh-nj18}{\emph{Phys. Rev. D} {\bfseries 112} (2025) 063039} [\href{https://arxiv.org/abs/2507.01100}{{\ttfamily 2507.01100}}].

\bibitem{Johns:2022yqy}
L.~Johns and Z.~Xiong, \emph{{Collisional instabilities of neutrinos and their interplay with fast flavor conversion in compact objects}}, \href{https://doi.org/10.1103/PhysRevD.106.103029}{\emph{Phys. Rev. D} {\bfseries 106} (2022) 103029} [\href{https://arxiv.org/abs/2208.11059}{{\ttfamily 2208.11059}}].

\bibitem{Xiong:2022zqz}
Z.~Xiong, L.~Johns, M.-R. Wu and H.~Duan, \emph{{Collisional flavor instability in dense neutrino gases}}, \href{https://doi.org/10.1103/PhysRevD.108.083002}{\emph{Phys. Rev. D} {\bfseries 108} (2023) 083002} [\href{https://arxiv.org/abs/2212.03750}{{\ttfamily 2212.03750}}].

\bibitem{Lin:2022dek}
Y.-C. Lin and H.~Duan, \emph{{Collision-induced flavor instability in dense neutrino gases with energy-dependent scattering}}, \href{https://doi.org/10.1103/PhysRevD.107.083034}{\emph{Phys. Rev. D} {\bfseries 107} (2023) 083034} [\href{https://arxiv.org/abs/2210.09218}{{\ttfamily 2210.09218}}].

\bibitem{Froustey:2025nbi}
J.~Froustey, \emph{{Predicting the outcome of collisional neutrino flavor conversion}}, \href{https://doi.org/10.1103/syxg-sqfn}{\emph{Phys. Rev. D} {\bfseries 112} (2025) 023029} [\href{https://arxiv.org/abs/2505.16961}{{\ttfamily 2505.16961}}].

\bibitem{Froustey:2026vhm}
J.~Froustey, F.~Foucart, C.~Hall, J.~P. Kneller, D.~Kundu, Z.~Lin, G.~C. McLaughlin and S.~Richers, \emph{{Neutrino flavor instabilities in neutron star mergers with moment transport: Slow, fast, and collisional modes}}, \href{https://doi.org/10.1103/htq2-d1t7}{\emph{Phys. Rev. D} {\bfseries 113} (2026) 063050} [\href{https://arxiv.org/abs/2601.02461}{{\ttfamily 2601.02461}}].

\bibitem{Dasgupta:2021gfs}
B.~Dasgupta, \emph{{Collective Neutrino Flavor Instability Requires a Crossing}}, \href{https://doi.org/10.1103/PhysRevLett.128.081102}{\emph{Phys. Rev. Lett.} {\bfseries 128} (2022) 081102} [\href{https://arxiv.org/abs/2110.00192}{{\ttfamily 2110.00192}}].

\bibitem{Burrows:2004vq}
A.~Burrows, S.~Reddy and T.~A. Thompson, \emph{{Neutrino opacities in nuclear matter}}, \href{https://doi.org/10.1016/j.nuclphysa.2004.06.012}{\emph{Nucl. Phys. A} {\bfseries 777} (2006) 356} [\href{https://arxiv.org/abs/astro-ph/0404432}{{\ttfamily astro-ph/0404432}}].

\end{thebibliography}\endgroup

\onecolumngrid

%\clearpage
\medskip
\begin{center}
\textbf{\large End Matter}
\end{center}
\twocolumngrid

\textbf{\textit{Neutrino--matter collisions}}---We summarize the estimates of collisional broadening used in the main text. We include charged-current absorption and production for $\nu_e$ and $\overline\nu_e$, with rates $\Gamma_a$ and $\Gamma_p$, and elastic neutrino--nucleon scattering for all flavors, with rate $\Gamma_s$. We approximate the damping of flavor coherence by
\begin{equation}
    \Gamma_\bp=\Gamma_s+\frac{\Gamma_a+\Gamma_p}{2}.
\end{equation} 
This approximation neglects the scattering gain term, which couples different angular modes of flavor coherence.

To estimate the rates quantitatively, we follow Ref.~\cite{Burrows:2004vq}. For neutrinos and antineutrinos, labeled by $\eta=\pm1$, the charged-current absorption and production rates are
\begin{align}
\Gamma_a^{(\eta)}
&=n_{\mathrm{in}}^{(\eta)}\sigma_\eta(E)
[1-f_\eta(E)],\\
\Gamma_p^{(\eta)}
&=n_{\mathrm{out}}^{(\eta)}\sigma_\eta(E)f_\eta(E),
\end{align}
with
\begin{equation}
\sigma_\eta(E)=
\frac{G_F^2|V_{ud}|^2}{\pi}(1+3g_A^2)
E_\eta\sqrt{E_\eta^2-m_e^2}\,
\Theta(E_\eta-m_e).
\end{equation}
Here $E_\eta=E+\eta(m_n-m_p)$ and $f_\eta(E)=[e^{(E_\eta-\eta\mu_e)/T}+1]^{-1}$. The nucleon densities are $(n_{\mathrm{in}},n_{\mathrm{out}})=(n_n,n_p)$ for neutrinos and $(n_p,n_n)$ for antineutrinos. The elastic scattering rate is
\begin{equation}
    \Gamma_s=\frac{G_F^2E^2}{\pi}\sum_{N=n,p}n_N(c_{V,N}^2+3c_A^2),
\end{equation}
where $c_{V,n}=-1/2$, $c_{V,p}=1/2-2\sin^2\theta_W$, and $c_A=g_A/2$. We neglect nucleon recoil and blocking and use free-nucleon densities $n_{n,p}=\rho X_{n,p}/m_u$.

To reproduce the numbers given in the main text, we take $X_n=0.9$ and $X_p=0.1$, at $E=20$~MeV and obtain
\begin{align}
    (\Gamma_a,\Gamma_p,\Gamma_s)_{\nu_e}
    &\simeq(0.92,0.026,0.29)\ \mathrm{km}^{-1},\\
    (\Gamma_a,\Gamma_p,\Gamma_s)_{\bar\nu_e}
    &\simeq(0.099,0.0045,0.29)\ \mathrm{km}^{-1}.
\end{align}
The corresponding off-diagonal loss widths $\Gamma=\Gamma_s+(\Gamma_a+\Gamma_p)/2$ are $0.77$ and $0.35\ \mathrm{km}^{-1}$, respectively, both smaller than the nonlocal refractive splitting $\delta_E\simeq3.65\ \mathrm{km}^{-1}$.

In Fig.~\ref{fig:splitting}, we show the approximate neutrinospheres using the transport opacity, which includes both beta processes and NC scattering; for the latter, we include the transport factor, so that the transport opacity is
\begin{equation}
    \Gamma_{\rm tr}=\Gamma_a+\Gamma_p+\Gamma_s(1-b/3),
\end{equation}
where the factor $1-b/3$ comes from the angular distribution $1+b\cos\vartheta$ for the scattering angle $\vartheta$. The neutrinosphere is defined by the condition that
\begin{equation}
    \Gamma_{\rm tr} |dr/d\log\Gamma_{\rm tr}|=1
\end{equation}
for neutrinos between 10~MeV and 30~MeV.
The aniso\-tropy factor is~\cite{Burrows:2004vq}
\begin{equation}
    b=\frac{\sum_{N=n,p}n_N (c_{V,N}^2-c_A^2)}{\sum_{N=n,p}n_N(c_{V,N}^2+3c_A^2)}.
\end{equation}

\onecolumngrid

\end{document}